\documentclass[aps,pre,reprint,twocolumn,superscriptaddress,floatfix,nofootinbib]{revtex4-2}
\usepackage{graphicx}
\usepackage{amsmath,amssymb,bm}
\usepackage{booktabs}
\usepackage{xcolor}

\newcommand{\qeff}{q_{\mathrm{eff}}}
\newcommand{\Trelax}{T_{\mathrm{relax}}}

\newcommand{\Hg}{H_{g}}

\newcommand{\Tc}{T_{c}}
\newcommand{\Tind}{T_{\mathrm{ind}}}
\newcommand{\Tdep}{T_{\mathrm{dep}}}

\begin{document}
\title{Reorganization of the Subleading Spectrum of Collective Fluctuations\\across Thermal Phase Transitions}

\author{Wei Liu}
\email{weiliu@xust.edu.cn}
\affiliation{%
	College of Sciences, Xi'an University of Science and Technology, Xi'an 710054, China
}%

\author{Fangfang Wang}
\thanks{These authors contributed equally to this work.}
\affiliation{
	Department of Systems Science, Faculty of Arts and Sciences, Beijing Normal University, Zhuhai 519087, China 
}

\author{Jiashun Ji}
\affiliation{%
	College of Sciences, Xi'an University of Science and Technology, Xi'an 710054, China
}%

\author{Kai Qi}
\affiliation{2020 X-Lab, Shanghai Institute of Microsystems and Information Technology, Chinese Academy of Sciences, Shanghai 200050, China} 

\author{Ying Tang}
\affiliation{Institute of Fundamental and Frontier Sciences, University of Electronic Science and Technology of China, Chengdu 611731, China} 

\author{Zengru Di}
\affiliation{
	Department of Systems Science, Faculty of Arts and Sciences, Beijing Normal University, Zhuhai 519087, China 
}%


\begin{abstract}
The divergence of the correlation length and the associated critical scaling near continuous phase transitions are well established; however, how collective fluctuations reorganize across the critical region remains less understood. Using the site-resolved Fisher information matrix, we show that the subleading spectrum of the two-dimensional Ising model develops a band-like structure that opens below and closes well above the critical temperature. Baseline-referenced spectral gaps and finite-size extrapolations locate its boundaries, while two extrema in the gap-entropy derivative reveal successive stages of internal redistribution that remain separated in the thermodynamic limit. Two-point correlations and lattice symmetry explain key features of the spectral banding, while finite-sample effects affect its visibility. 
Applying the same scale-dependent reconstruction measure, we find that reconstruction extends over a broad temperature range in the Ising and four-state Potts models, but is compressed and nearly synchronized in the first-order eight-state Potts model. The 3D Ising model exhibits analogous opening–closure reorganization. These findings reveal how collective statistical weight reorganizes beyond principal-mode condensation.

\end{abstract}

\maketitle

Phase transitions are characterized by order parameters, response functions, and correlation functions \cite{onsager1944,yang1952,fisher1967,stanley1987}.
At continuous transitions, a diverging correlation length signals collective behavior.
Renormalization-group theory eliminates short-wavelength degrees of freedom, leaving long-wavelength fluctuations to govern critical fixed points, scaling, and universality \cite{kadanoff1966,wilson1971,wilsonkogut1974,stanley1987}.


Fisher information geometry provides a complementary framework for characterizing parameter-dependent statistical distributions \cite{fisher1922,ruppeiner1995,crooks2007}. Its metric deformations, susceptibilities, and curvature capture anisotropic responses and critical behavior near phase transitions \cite{brody1995,janke2004,prokopenko2011}. While most studies focus on a few global thermodynamic parameters, the site-resolved formulation extends this geometry to independent local fields, yielding an $N\times N$ Fisher matrix whose eigenvalues quantify collective fluctuation weights and whose eigenvectors resolve the spatial organization of collective modes. For the exponential family considered here, this matrix is exactly the covariance matrix of local observables. Moreover, it shares its nonzero eigenvalues with the corresponding configuration-space Gram matrix, linking the spatial fluctuation modes to eigen-microstates \cite{li2016,hu2019eigen}.


Principal component analysis (PCA) diagonalizes the configuration covariance matrix \cite{wang2016pca,wetzel2017,hu2017pca,imura2014,panda2023pca,bradde2017}, while eigen-microstate analysis gives its spectral components a physical interpretation in terms of collective fluctuation modes \cite{li2016,hu2019eigen}. Previous studies have established principal-mode condensation and eigenvalue-based critical criteria, extending this framework to renormalization-group scaling and universality \cite{li2016,hu2019eigen,sun2021,liu2022rg}. Eigen-microstate analysis has also been applied to continuous, discontinuous, and self-organized transitions \cite{li2021living,jia2024,zhang2024soc}. Despite these advances, how the broader subleading spectrum organizes with temperature, redistributes its statistical weight, and reconstructs across scales remains less systematically understood.


Higher-order cluster-geometric transitions provide landmarks for probing spectral reorganization across criticality. Here, ``higher order'' denotes a cluster-geometric or statistical marker. Microcanonical inflection-point analysis and its canonical counterpart establish the transition framework \cite{schnabel2011,qi2018,wang2026canonical}, with geometric identifications following Refs.~\cite{sitarachu2020,sitarachu2022,liu2025}. On heating, disordered structures disrupt an already condensed dominant mode, with $\Tind$ marking an independent-cluster stage while condensation persists. On cooling, initially comparable noncondensed modes reorganize toward a dominant mode, with $\Tdep$ marking a dependent-cluster stage. These pseudo-transitions identify characteristic stages of continuous collective reorganization \cite{sitarachu2022,liu2025}. Yet the organization and evolution of the subleading spectrum around these landmarks, and its differences between continuous and first-order transitions, remain unclear.

\begin{figure*}[t]
\centering
\includegraphics[width=0.98\textwidth]{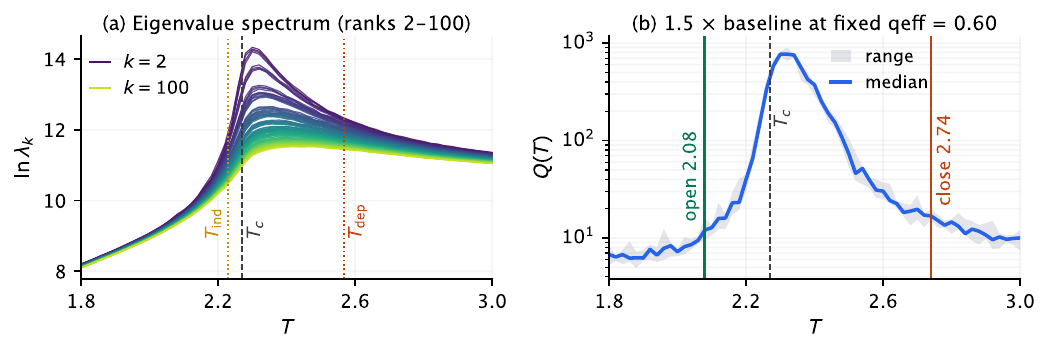}
\caption{Opening and closure of the subleading spectrum. (a) Eigenvalues of ranks $2$–$100$ at $L=128$, colored by rank from purple (low) to yellow (high), form band-like groups near criticality before contracting. Vertical lines indicate $\Tind$, $\Tc$, and $\Tdep$ for reference, not the spectral opening and closure boundaries. (b) Adjacent-gap ratio $Q(T)$ at $\qeff=0.60$ for $L=128$, showing the median and range across five replicates, and finite-size aggregated opening and closure temperatures ($2.08$ and $2.74$; green and orange), defined by the $1.5\times$-baseline gap criterion.}
\label{fig:spectrum}
\end{figure*}

We address this question by analyzing the nonzero eigenvalue spectrum of the site-resolved Fisher matrix, focusing on modes of rank $2$ and higher. In the two-dimensional Ising model, the subleading spectrum develops band-like groups that subsequently close. Baseline-referenced gaps identify the reorganization boundaries, while extrema in the gap-entropy derivative reveal successive stages of internal redistribution. Two-point correlations and lattice symmetry explain key features of the spectral grouping, while finite-sample statistics affect their visibility. Supplemental analyses of the continuous four-state and first-order eight-state Potts models reveal contrasting patterns of scale-dependent spectral reconstruction, while the three-dimensional Ising model exhibits analogous opening–closure reorganization \cite{wu1982,baxter1973,cardy1980,lee1990}. Together, these results establish the organization, physical origin, and internal dynamics of subleading collective fluctuations across thermal phase transitions. Further details are in Supplemental Material \cite{sm}.

\emph{Fisher spectrum of collective fluctuations---} 
For a configuration $\mathbf s$ of spins $s_i$ and dimensionless local fields $\bm\eta=\{\eta_i\}$, the Gibbs distribution is
\[
 P(\mathbf s\mid\bm\eta)=\frac{1}{Z(\bm\eta)}
 \exp\!\left[-\beta H_0(\mathbf s)+\sum_i\eta_i s_i\right],
\]
where $H_0$ is the zero-field Hamiltonian, $\beta$ the inverse temperature, and $Z(\bm\eta)$ the partition function. The Fisher metric is
\begin{equation}
 g_{ij}=\left\langle
 \frac{\partial\ln P(\mathbf s\mid\bm\eta)}{\partial\eta_i}
 \frac{\partial\ln P(\mathbf s\mid\bm\eta)}{\partial\eta_j}\right\rangle
 =\langle s_is_j\rangle-\langle s_i\rangle\langle s_j\rangle .
 \label{eq:fisher}
\end{equation}
For sampled configurations, diagonalization of the empirical covariance gives eigenvalues $\lambda_k$ and normalized weights $w_k=\lambda_k/\sum_j\lambda_j$; an overall Gram-matrix normalization cancels from all weights and logarithmic gaps used below (SM Sec. I \cite{sm}).

In the ordered regime, eigen-microstate condensation is principal-mode condensation: the leading mode captures the dominant magnetization fluctuation, with weight approaching the squared spontaneous magnetization in the thermodynamic limit. Subleading ranks gain normalized weight near criticality, redistributing statistical weight from the leading mode into a broad collective hierarchy.

Figure~\ref{fig:spectrum}(a) directly shows collapsed subleading lines at low temperature, their separation into rank-resolved band-like groups on heating, maximal span just above $\Tc$, and contraction at high temperature. This opening--expanded-state--closure sequence motivates the boundary, entropy, and symmetry analyses below.

\emph{Opening and closure boundaries---}
For adjacent differences $\delta_k=w_k-w_{k+1}$, we define
\begin{equation}
 Q(T,K)=\frac{\max_{k\in\mathcal I_K}|\delta_k|}
 {\operatorname{median}_{k\in\mathcal I_K}|\delta_k|+\epsilon},
 \label{eq:Q}
\end{equation}
where $\mathcal I_K$ is a retained subleading window and $\epsilon$ a numerical guard. A peak identifies a large gap relative to typical local spacing. Persistent crossings of $\mu r_{\mathrm{lo}}$ and $\mu r_{\mathrm{hi}}$, where $r_{\mathrm{lo}}$ and $r_{\mathrm{hi}}$ are median reference levels, define opening and closure for $\mu=1.3,1.5,1.7,2.0$. Reference windows and independent replicates are aggregated before size extrapolation (SM Sec. II and Table S1 \cite{sm}).

Because a fixed rank cutoff samples different spatial scales at different $L$, we compare sizes at fixed effective wavevector $\qeff(K,L)$, interpolated over cumulative Fourier-shell multiplicities,
\begin{equation}
 \qeff(K,L)=\frac{2\pi}{L}\sqrt{m_K}.
 \label{eq:qeff}
\end{equation}
Here $m_K$ is the squared shell radius at cumulative mode count $K$; $\qeff$ is a rank-equivalent coordinate for the cumulative Fourier-shell cutoff. We use $\qeff=0.60$ as the central scale and neighboring scales for sensitivity tests [Fig.~\ref{fig:spectrum}(b)]. Ranks $2$--$100$ visualize morphology, fixed-$\qeff$ windows define boundaries, and the $K=2001$ entropy analysis probes a broader spacing hierarchy.

\begin{figure*}[t]
\centering
\includegraphics[width=0.96\textwidth]{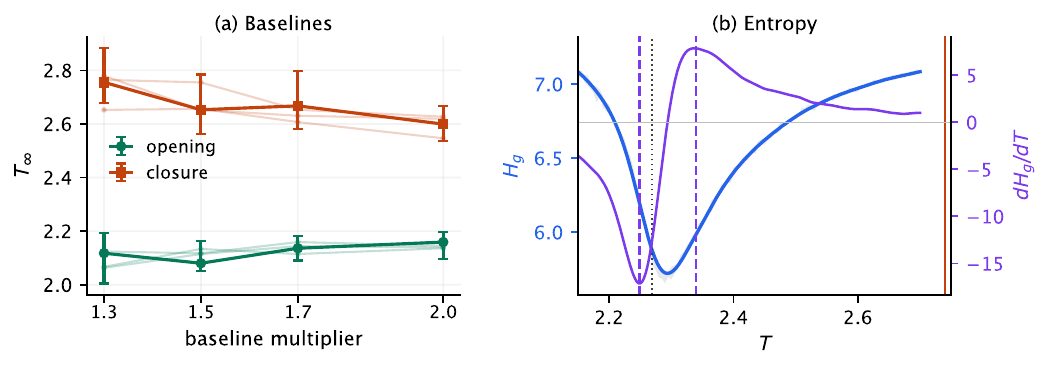}
\caption{Threshold boundaries and entropy landmarks. (a) Extrapolated opening and closure temperatures versus baseline multiplier, with paired-bootstrap intervals at $\qeff=0.60$ (emphasized) and $\qeff=0.45,0.75,0.90$ (faint). All four primary-scale width intervals exclude zero. (b) Gap entropy $H_g$ and its smoothing-spline derivative at $L=128$. Purple dashed lines indicate the entropy landmarks, $T_H^{\mathrm{open}}=2.249$ and $T_H^{\mathrm{close}}=2.340$.}
\label{fig:boundaries}
\end{figure*}

Fig.~\ref{fig:boundaries}(a) shows that the extrapolated opening and closure boundaries remain separated for all four baseline multipliers. The intervening interval narrows with increasing multiplier but remains finite across spectral scales, fit forms, and size windows; the bootstrap intervals and full sensitivity analysis are given in SM \cite{sm}.



\emph{Spectral-gap-entropy correspondence---} The baseline ratio detects prominent isolated gaps. To characterize the retained spacing distribution, we use logarithmic gaps $g_k=\ln\lambda_k-\ln\lambda_{k+1}$, normalize them to $\pi_k=g_k/\sum_jg_j$ within the retained window, and define
\begin{equation}
 \Hg(T,K)=-\sum_k\pi_k\ln\pi_k .
 \label{eq:Hg}
\end{equation}
A decreasing $\Hg$ marks concentration into a smaller number of dominant spacings; an increasing $\Hg$ marks redistribution toward a more uniform hierarchy. Minima and maxima of $d\Hg/dT$ locate the fastest decrease and increase, denoted $T_H^{\mathrm{open}}$ and $T_H^{\mathrm{close}}$, respectively (SM \cite{sm}).

At $L=128$, two derivative extrema identify rapid gap redistribution at $T_H^{\mathrm{open}}=2.249$ and $T_H^{\mathrm{close}}=2.340$ [Fig.~\ref{fig:boundaries}(b)]. Finite-size extrapolation preserves their separation, with both stages remaining inside the opening--closure interval. The bootstrap intervals and sensitivity to smoothing methods are given in SM Sec.~III and Tables S6--S7 \cite{sm}.
The opening landmark lies just above $\Tind=2.229$, where rapid gap redistribution accompanies disruption of the ordered hierarchy while the dominant mode remains condensed. The closure landmark extrapolates to near $\Tc$. Q crossings locate the opening--closure interval, whereas entropy extrema identify rapid internal stages within it.



\emph{Two-point correlations and lattice symmetry---}
For a translationally invariant equilibrium covariance, Fourier modes diagonalize Eq.~\eqref{eq:fisher}, yielding the static structure factor $S(\mathbf q)$. Hermiticity gives $S(\mathbf q)=S(-\mathbf q)$, while the square-lattice $D_4$ group organizes wavevectors into symmetry orbits, typically containing four or eight members. Sorting their weights produces nearly degenerate blocks separated by gaps. Critical scattering enhances the contrast between blocks, whereas finite sampling broadens them. The observed banding is thus a symmetry-organized structure of the equal-time statistical spectrum \cite{cohen2016}.


\begin{figure*}[t]
\centering
\includegraphics[width=0.99\textwidth]{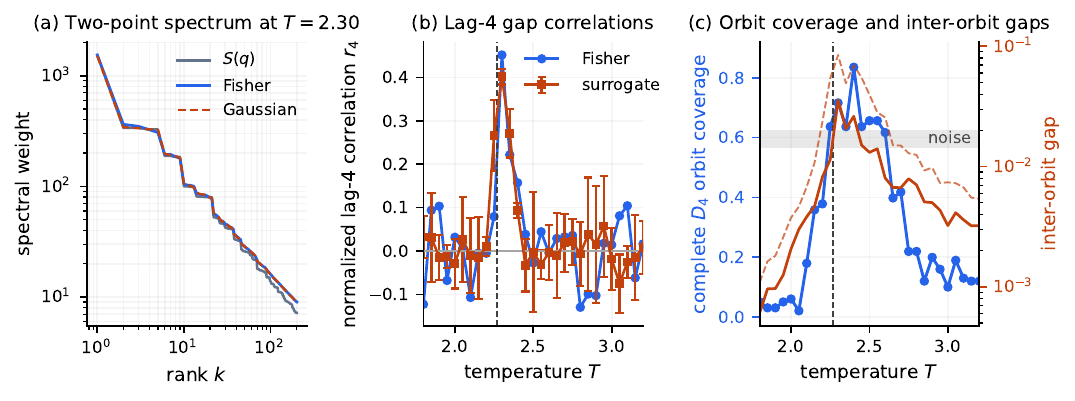}
\caption{Two-point correlations and finite-sample resolution of the spectral grouping at $L=128$. (a) Sorted structure-factor, Fisher-sample, and Gaussian-surrogate spectra at $T=2.30$. (b) Normalized rank-lag-4 gap correlation, with four-surrogate means and sample standard deviations. (c) Complete-$D_4$-orbit coverage (blue, left), median and upper-quartile inter-orbit spectral gaps (orange, right), and heuristic sampling scales $1/\sqrt{M}$--$\sqrt{2/M}$ (gray band).}
\label{fig:symmetry}
\end{figure*}

At $T=2.30$, a Gaussian random-field surrogate with the measured $S(q)$ and the same sample depth closely reproduces the Fisher rank spectrum [Fig.~\ref{fig:symmetry}(a)]. To resolve the periodic organization of the spectrum, we calculate the autocorrelation $r_\ell$ of rolling-median-detrended spectral gaps, where $\ell$ is the separation between gaps in spectral rank; $r_2$ and $r_4$ thus probe correlations between gaps separated by two and four ranks, respectively. At $T=2.30$, the Fisher spectrum gives $r_4=0.452$, compared with $0.402\pm0.018$ for four Gaussian surrogates. Merging $\mathbf q$ and $-\mathbf q$ removes the consistent critical-window ordering $r_4>r_2$ [Fig.~\ref{fig:symmetry}(b)], supporting a contribution from conjugate-mode degeneracy to the four-rank correlation. Complete $D_4$ orbit blocks cover $64$--$84\%$ of retained positions near criticality, compared with a few percent at low temperature; the median inter-orbit gap reaches $3.6\times10^{-2}$, exceeding the sampling scales $1/\sqrt{M}=0.0141$ and $\sqrt{2/M}=0.0200$ [Fig.~\ref{fig:symmetry}(c)]. Two-point correlations and lattice symmetry thus account for the principal features of the grouping, while finite-sample statistics control its visibility.

\emph{Scale-dependent spectral reconstruction across transition types---}
Having characterized the opening and closure of the band-like spectral organization, we next examine how the subleading hierarchy is reconstructed toward its high-temperature form across different spectral scales. We compare the return toward the high-temperature hierarchy across spectral scales for the Ising, four-state Potts, and eight-state Potts models. Using the normalized weights $w_k$ defined above, define the logarithmic width and normalized reconstruction contour by
\begin{align}
 W_K&=\operatorname{std}_{2\leq k\leq K}\left[\ln w_k\right],\nonumber\\
 C_K(T)&=\frac{W_K-W_{K,\infty}}
 {W_K(T_{\mathrm{peak}})-W_{K,\infty}} .
 \label{eq:CK}
\end{align}
We use $C=0.5,0.2,0.1$; $\Trelax(K,L;C)$ is the first downward crossing of $C_K(T)=C$ after the maximum of $W_K(T)$. It is an operational temperature for equilibrium spectral reconstruction, not a dynamical relaxation time. Common encoding, truncation, and aggregation procedures are given in SM Sec.~V \cite{sm}.


\begin{figure*}[t]
\centering
\includegraphics[width=0.99\textwidth]{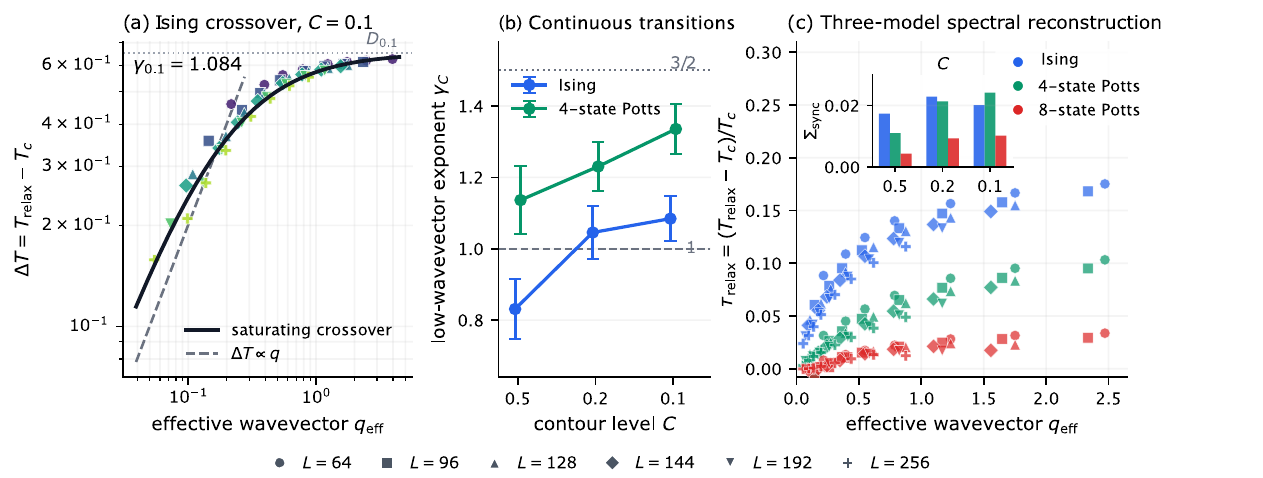}
\caption{Scale-dependent spectral reconstruction across transition types. (a) Ising $\Delta T=\Trelax-\Tc$ at $C=0.1$ for six sizes, with the saturating crossover of Eq.~\eqref{eq:crossover}, a unit-slope guide, and saturation $D_{0.1}$. (b) Low-wavevector exponents $\gamma_C$ for the continuous transitions; reference lines mark $1$ and $3/2$. (c) Reduced offset $\tau_{\mathrm{relax}}=(\Trelax-\Tc)/\Tc$ at $C=0.5$ for five-replicate means at $L=64$--$256$. The inset shows scale dispersion $\Sigma_{\mathrm{sync}}$ at all three contours. Continuous transitions produce extended, scale-dependent reconstruction; the first-order eight-state transition produces compressed, nearly synchronized reconstruction.}
\label{fig:relaxation}
\end{figure*}

The Ising reconstruction temperatures increase at low wavevector and saturate at high wavevector [Fig.~\ref{fig:relaxation}(a)]. We describe this dependence by
\begin{equation}
 \Delta T_{\mathrm{relax}}(q)=D_C
 \frac{(q/q_{\times,C})^{\gamma_C}}{1+(q/q_{\times,C})^{\gamma_C}},
 \label{eq:crossover}
\end{equation}
where $D_C$ is the high-wavevector saturation and $q_{\times,C}$ the half-saturation wavevector. The fitted low-wavevector exponents increase with contour depth. The deepest Ising contour is consistent with $1/\nu=1$, while the four-state Potts exponents are systematically larger and approach $3/2$ at the deepest contour [Fig.~\ref{fig:relaxation}(b)]. Fit parameters and possible logarithmic corrections are discussed in SM Sec.~V and Table S9 \cite{sm}.

This scale ordering is consistent with correlation-length matching. For critical scattering $S(q,t)=q^{-2+\eta}F(q\xi)$, with $t=(T-\Tc)/\Tc$ and $\xi\sim t^{-\nu}$ \cite{fisher1967,stanley1987}, a fixed reconstruction contour satisfies
\begin{align}
 \qeff\,\xi[\Trelax(\qeff)]&\simeq c_C,
 \qquad \tau_{\mathrm{relax}}\propto\qeff^{1/\nu},\nonumber\\
 \tau_{\mathrm{relax}}&=\frac{\Trelax-\Tc}{\Tc},
 \label{eq:matching}
\end{align}
where $c_C$ is a contour-dependent constant and $\tau_{\mathrm{relax}}$ is the reduced temperature offset. Independent matching diagnostics support this interpretation (SM Sec.~V \cite{sm}).

The eight-state Potts model retains this scale ordering but compresses it into a much narrower interval, with smaller scale dispersion than either continuous model [Fig.~\ref{fig:relaxation}(c)]. Its reconstruction is therefore nearly scale synchronized, in contrast to the extended, scale-dependent reconstruction at the continuous transitions (SM Sec.~VII \cite{sm}).
For the Ising model, $\Tdep=2.567$ falls within this broad reconstruction interval, placing dependent-cluster organization within the scale-ordered release of the fluctuation hierarchy rather than at a unique spectral crossing.

As a cross-dimensional test, we further examine the three-dimensional Ising model. At the central scale $\qeff=0.60$, the extrapolated opening temperatures ($4.375$–$4.482$) fall within the rigorous critical-temperature bounds $4.3594<T_c<4.6206$ established by Qiu \cite{qiu2026bounds}, whereas the closure temperatures ($4.790$–$4.961$) lie above the upper bound. The resulting positive reorganization widths across all four threshold multipliers support an analogous opening–closure organization beyond two dimensions. Additional gap-entropy and rank-correlation analyses characterize its internal spectral organization (SM Sec. VIII \cite{sm}).

\emph{Discussion---}
The Fisher spectrum reveals a finite-width reorganization across criticality: collapsed subleading modes separate into band-like groups and subsequently reconverge. Primary finite-size extrapolations and most sensitivity analyses support a nonzero separation between the opening and closure boundaries. Extrema in the temperature derivative of the gap entropy identify successive stages of internal redistribution, while the high-temperature branch exhibits scale-dependent spectral reconstruction. Thus, criticality involves a hierarchy of collective organizational processes beyond principal-mode condensation \cite{hu2019eigen,sun2021}.

Fourier conjugacy and $D_4$ symmetry supply orbit degeneracies, critical scattering supplies contrast, and finite sampling controls visibility. This motivates an analogy with band organization in solids: symmetry organizes collective modes into multiplets, while temperature controls their statistical weights. The analogy concerns collective statistical modes organized by symmetry and their temperature-dependent weights, rather than microscopic dynamical excitations. On cooling, interactions and thermal fluctuations organize this hierarchy before principal-mode condensation; above $\Tc$, continuous transitions produce extended scale-dependent reconstruction, whereas the first-order eight-state Potts transition produces compressed, nearly synchronized reconstruction.

The subleading Fisher spectrum thus reveals how collective statistical weight is organized before principal-mode condensation and redistributed as that organization dissolves. It connects cluster-geometric landmarks to a hierarchy-wide process of assembly, restructuring, and release across the transition. Because this construction requires only equilibrium configurations, it can be extended to frustrated $J_1$--$J_2$ magnets, spin glasses, and phase transitions on complex networks, where competing interactions or heterogeneous connectivity may generate distinct forms of spectral organization. Such extensions can clarify how interaction structure shapes collective reorganization and establish quantitative links among Fisher spectra, cluster geometry, response functions, and higher-order correlations in complex systems.

\begin{acknowledgments}
Wei Liu would like to thank Prof. Zhengxin Yan for his valuable discussion. This work was supported by China's National Natural Science Foundation Grant Nos. 12575033 and 12304257. Wei Liu acknowledges support from the Natural Science Basic Research Program of Shaanxi (Program No. 2026JC-YBMS-0038). Computing resources were provided by the Interdisciplinary Intelligence Supercomputing Center of Beijing Normal University, Zhuhai. The authors also acknowledge the assistance of ChatGPT (OpenAI) and Kimi (Moonshot AI) in language editing and manuscript refinement.
\end{acknowledgments}

\nocite{
    metropolis1953,
    glauber1963,
    hukushima1996,
    earl2005,
    efron1979,
    reinsch1967,
    craven1978}

\bibliography{references}

@misc{sm,
  author = {{Supplemental Material}},
  title = {Numerical ensembles, operational protocols, finite-size extraction, symmetry diagnostics, relaxation definitions, and additional results for the Potts and three-dimensional Ising models},
  year = {2026}
}

@article{onsager1944,
  author = {Onsager, Lars},
  title = {Crystal Statistics. {I}. {A} Two-Dimensional Model with an Order-Disorder Transition},
  journal = {Physical Review},
  volume = {65},
  pages = {117--149},
  year = {1944},
  doi = {10.1103/PhysRev.65.117}
}

@article{yang1952,
  author = {Yang, C. N.},
  title = {The Spontaneous Magnetization of a Two-Dimensional {I}sing Model},
  journal = {Physical Review},
  volume = {85},
  pages = {808--816},
  year = {1952},
  doi = {10.1103/PhysRev.85.808}
}

@article{kadanoff1966,
  author = {Kadanoff, Leo P.},
  title = {Scaling laws for {I}sing models near {$T_c$}},
  journal = {Physics Physique Fizika},
  volume = {2},
  pages = {263--272},
  year = {1966},
  doi = {10.1103/PhysicsPhysiqueFizika.2.263}
}

@article{wilson1971,
  author = {Wilson, Kenneth G.},
  title = {Renormalization Group and Critical Phenomena. {I}. {R}enormalization Group and the {K}adanoff Scaling Picture},
  journal = {Physical Review B},
  volume = {4},
  pages = {3174--3183},
  year = {1971},
  doi = {10.1103/PhysRevB.4.3174}
}

@article{wilsonkogut1974,
  author = {Wilson, Kenneth G. and Kogut, John},
  title = {The renormalization group and the $\epsilon$ expansion},
  journal = {Physics Reports},
  volume = {12},
  pages = {75--199},
  year = {1974},
  doi = {10.1016/0370-1573(74)90023-4}
}

@article{fisher1967,
  author = {Fisher, Michael E. and Burford, Robert J.},
  title = {Theory of Critical-Point Scattering and Correlations. {I}. {T}he {I}sing Model},
  journal = {Physical Review},
  volume = {156},
  pages = {583--622},
  year = {1967},
  doi = {10.1103/PhysRev.156.583}
}

@book{stanley1987,
  author = {Stanley, H. Eugene},
  title = {Introduction to Phase Transitions and Critical Phenomena},
  publisher = {Oxford University Press},
  address = {Oxford},
  year = {1987},
  isbn = {9780195053166},
  note = {First published in 1971}
}

@article{fisher1922,
  author = {Fisher, R. A.},
  title = {On the mathematical foundations of theoretical statistics},
  journal = {Philosophical Transactions of the Royal Society of London. Series A},
  volume = {222},
  pages = {309--368},
  year = {1922},
  doi = {10.1098/rsta.1922.0009}
}

@article{ruppeiner1995,
  author = {Ruppeiner, George},
  title = {Riemannian geometry in thermodynamic fluctuation theory},
  journal = {Reviews of Modern Physics},
  volume = {67},
  pages = {605--659},
  year = {1995},
  doi = {10.1103/RevModPhys.67.605}
}

@article{brody1995,
  author = {Brody, Dorje and Rivier, Nicolas},
  title = {Geometrical aspects of statistical mechanics},
  journal = {Physical Review E},
  volume = {51},
  pages = {1006--1011},
  year = {1995},
  doi = {10.1103/PhysRevE.51.1006}
}

@article{janke2004,
  author = {Janke, W. and Johnston, D. A. and Kenna, R.},
  title = {Information geometry and phase transitions},
  journal = {Physica A: Statistical Mechanics and its Applications},
  volume = {336},
  pages = {181--186},
  year = {2004},
  doi = {10.1016/j.physa.2004.01.023}
}

@article{prokopenko2011,
  author = {Prokopenko, Mikhail and Lizier, Joseph T. and Obst, Oliver and Wang, X. Rosalind},
  title = {Relating Fisher information to order parameters},
  journal = {Physical Review E},
  volume = {84},
  pages = {041116},
  year = {2011},
  doi = {10.1103/PhysRevE.84.041116}
}

@article{crooks2007,
  author = {Crooks, Gavin E.},
  title = {Measuring Thermodynamic Length},
  journal = {Physical Review Letters},
  volume = {99},
  pages = {100602},
  year = {2007},
  doi = {10.1103/PhysRevLett.99.100602}
}

@article{li2016,
  author = {Li, Xiao-Teng and Chen, Xiao-Song},
  title = {Critical Behaviors and Finite-Size Scaling of Principal Fluctuation Modes in Complex Systems},
  journal = {Communications in Theoretical Physics},
  volume = {66},
  pages = {355--362},
  year = {2016},
  doi = {10.1088/0253-6102/66/3/355}
}

@article{hu2019eigen,
  author = {Hu, Gao-Ke and Liu, Teng and Liu, Mao-Xin and Chen, Wei and Chen, Xiao-Song},
  title = {Condensation of eigen microstate in statistical ensemble and phase transition},
  journal = {Science China Physics, Mechanics \& Astronomy},
  volume = {62},
  pages = {990511},
  year = {2019},
  doi = {10.1007/s11433-018-9353-x}
}

@article{sun2021,
  author = {Sun, Yu and Hu, Gao-Ke and Zhang, Yong-Wen and Lu, Bo and Lu, Zheng-Hui and Fan, Jing-Fang and Li, Xiao-Teng and Deng, Qi-Min and Chen, Xiao-Song},
  title = {Eigen microstates and their evolutions in complex systems},
  journal = {Communications in Theoretical Physics},
  volume = {73},
  pages = {065603},
  year = {2021},
  doi = {10.1088/1572-9494/abf127}
}

@article{liu2022rg,
  author = {Liu, Teng and Hu, Gao-Ke and Dong, Jia-Qi and Fan, Jing-Fang and Liu, Mao-Xin and Chen, Xiao-Song},
  title = {Renormalization Group Theory of Eigen Microstates},
  journal = {Chinese Physics Letters},
  volume = {39},
  pages = {080503},
  year = {2022},
  doi = {10.1088/0256-307X/39/8/080503}
}

@article{jia2024,
  author = {Jia, Yong-Nan and Han, Jia-Li and Li, Qing},
  title = {Noise-induced phase transition in the Vicsek model through eigen microstate methodology},
  journal = {Chinese Physics B},
  volume = {33},
  pages = {090501},
  year = {2024},
  doi = {10.1088/1674-1056/ad5aed}
}

@article{li2021living,
  author = {Li, Xu and Xue, Ting-Ting and Sun, Yu and Fan, Jing-Fang and Li, Hui and Liu, Mao-Xin and Han, Zhan-Gang and Di, Zeng-Ru and Chen, Xiao-Song},
  title = {Discontinuous and continuous transitions of collective behaviors in living systems},
  journal = {Chinese Physics B},
  volume = {30},
  pages = {128703},
  year = {2021},
  doi = {10.1088/1674-1056/ac3c3f}
}

@article{zhang2024soc,
  author = {Zhang, Yong-Wen and Liu, Mao-Xin and Hu, Gao-Ke and Liu, Teng and Chen, Xiao-Song},
  title = {Eigen microstates in self-organized criticality},
  journal = {Physical Review E},
  volume = {109},
  pages = {044130},
  year = {2024},
  doi = {10.1103/PhysRevE.109.044130}
}

@article{schnabel2011,
  author = {Schnabel, Stefan and Seaton, Daniel T. and Landau, David P. and Bachmann, Michael},
  title = {Microcanonical entropy inflection points: Key to systematic understanding of transitions in finite systems},
  journal = {Physical Review E},
  volume = {84},
  pages = {011127},
  year = {2011},
  doi = {10.1103/PhysRevE.84.011127}
}

@article{qi2018,
  author = {Qi, Kai and Bachmann, Michael},
  title = {Classification of Phase Transitions by Microcanonical Inflection-Point Analysis},
  journal = {Physical Review Letters},
  volume = {120},
  pages = {180601},
  year = {2018},
  doi = {10.1103/PhysRevLett.120.180601}
}

@article{sitarachu2020,
  author = {Sitarachu, Kedkanok and Bachmann, Michael},
  title = {Phase Transitions in the Two-Dimensional {I}sing Model from the Microcanonical Perspective},
  journal = {Journal of Physics: Conference Series},
  volume = {1483},
  pages = {012009},
  year = {2020},
  doi = {10.1088/1742-6596/1483/1/012009}
}

@article{sitarachu2022,
  author = {Sitarachu, Kedkanok and Bachmann, Michael},
  title = {Evidence for additional third-order transitions in the two-dimensional {I}sing model},
  journal = {Physical Review E},
  volume = {106},
  pages = {014134},
  year = {2022},
  doi = {10.1103/PhysRevE.106.014134}
}

@article{liu2025,
  author = {Liu, Wei and Zhang, Xin and Shi, Lei and Qi, Kai and Li, Xiang and Wang, Fangfang and Di, Zengru},
  title = {Geometric properties of the additional third-order transitions in the two-dimensional {P}otts model},
  journal = {Physical Review E},
  volume = {111},
  pages = {054128},
  year = {2025},
  doi = {10.1103/PhysRevE.111.054128}
}

@article{wu1982,
  author = {Wu, F. Y.},
  title = {The {P}otts model},
  journal = {Reviews of Modern Physics},
  volume = {54},
  pages = {235--268},
  year = {1982},
  doi = {10.1103/RevModPhys.54.235}
}

@article{baxter1973,
  author = {Baxter, R. J.},
  title = {{P}otts model at the critical temperature},
  journal = {Journal of Physics C: Solid State Physics},
  volume = {6},
  pages = {L445--L448},
  year = {1973},
  doi = {10.1088/0022-3719/6/23/005}
}

@article{cardy1980,
  author = {Cardy, John L. and Nauenberg, M. and Scalapino, D. J.},
  title = {Scaling theory of the {P}otts-model multicritical point},
  journal = {Physical Review B},
  volume = {22},
  pages = {2560--2568},
  year = {1980},
  doi = {10.1103/PhysRevB.22.2560}
}

@article{lee1990,
  author = {Lee, Jooyoung and Kosterlitz, J. M.},
  title = {New numerical method to study phase transitions},
  journal = {Physical Review Letters},
  volume = {65},
  pages = {137--140},
  year = {1990},
  doi = {10.1103/PhysRevLett.65.137}
}

@article{metropolis1953,
  author = {Metropolis, Nicholas and Rosenbluth, Arianna W. and Rosenbluth, Marshall N. and Teller, Augusta H. and Teller, Edward},
  title = {Equation of State Calculations by Fast Computing Machines},
  journal = {The Journal of Chemical Physics},
  volume = {21},
  pages = {1087--1092},
  year = {1953},
  doi = {10.1063/1.1699114}
}

@article{glauber1963,
  author = {Glauber, Roy J.},
  title = {Time-Dependent Statistics of the {I}sing Model},
  journal = {Journal of Mathematical Physics},
  volume = {4},
  pages = {294--307},
  year = {1963},
  doi = {10.1063/1.1703954}
}

@article{hukushima1996,
  author = {Hukushima, Koji and Nemoto, Koji},
  title = {Exchange {M}onte {C}arlo Method and Application to Spin Glass Simulations},
  journal = {Journal of the Physical Society of Japan},
  volume = {65},
  pages = {1604--1608},
  year = {1996},
  doi = {10.1143/JPSJ.65.1604}
}

@article{earl2005,
  author = {Earl, David J. and Deem, Michael W.},
  title = {Parallel tempering: Theory, applications, and new perspectives},
  journal = {Physical Chemistry Chemical Physics},
  volume = {7},
  pages = {3910--3916},
  year = {2005},
  doi = {10.1039/B509983H}
}

@article{efron1979,
  author = {Efron, B.},
  title = {Bootstrap Methods: Another Look at the Jackknife},
  journal = {The Annals of Statistics},
  volume = {7},
  pages = {1--26},
  year = {1979},
  doi = {10.1214/aos/1176344552}
}

@article{reinsch1967,
  author = {Reinsch, Christian H.},
  title = {Smoothing by spline functions},
  journal = {Numerische Mathematik},
  volume = {10},
  pages = {177--183},
  year = {1967},
  doi = {10.1007/BF02162161}
}

@article{craven1978,
  author = {Craven, Peter and Wahba, Grace},
  title = {Smoothing noisy data with spline functions},
  journal = {Numerische Mathematik},
  volume = {31},
  pages = {377--403},
  year = {1978},
  doi = {10.1007/BF01404567}
}

@book{cohen2016,
  author = {Cohen, Marvin L. and Louie, Steven G.},
  title = {Fundamentals of Condensed Matter Physics},
  publisher = {Cambridge University Press},
  address = {Cambridge},
  year = {2016},
  isbn = {9780521513319},
  doi = {10.1017/CBO9781139031783}
}

@article{wang2026canonical,
  author = {Wang, Fangfang and Liu, Wei and Qi, Kai and Cui, Zidong and Tang, Ying and Di, Zengru},
  title = {Canonical criterion for third-order transitions identified by microcanonical inflection-point analysis},
  journal = {Physical Review E},
  volume = {114},
  pages = {034118},
  year = {2026},
  doi = {10.1103/ypvb-3zn3}
}

@article{wang2016pca,
  author = {Wang, Lei},
  title = {Discovering phase transitions with unsupervised learning},
  journal = {Physical Review B},
  volume = {94},
  pages = {195105},
  year = {2016},
  doi = {10.1103/PhysRevB.94.195105}
}

@article{wetzel2017,
  author = {Wetzel, Sebastian J.},
  title = {Unsupervised learning of phase transitions: From principal component analysis to variational autoencoders},
  journal = {Physical Review E},
  volume = {96},
  pages = {022140},
  year = {2017},
  doi = {10.1103/PhysRevE.96.022140}
}

@article{hu2017pca,
  author = {Hu, Wenjian and Singh, Rajiv R. P. and Scalettar, Richard T.},
  title = {Discovering phases, phase transitions, and crossovers through unsupervised machine learning: A critical examination},
  journal = {Physical Review E},
  volume = {95},
  pages = {062122},
  year = {2017},
  doi = {10.1103/PhysRevE.95.062122}
}

@article{imura2014,
  author = {Imura, Yukinari and Okubo, Tsuyoshi and Morita, Satoshi and Okunishi, Kouichi},
  title = {Snapshot Spectrum and Critical Phenomenon for Two-Dimensional Classical Spin Systems},
  journal = {Journal of the Physical Society of Japan},
  volume = {83},
  pages = {114002},
  year = {2014},
  doi = {10.7566/JPSJ.83.114002}
}

@article{panda2023pca,
  author = {Panda, Rajat K. and Verdel, Roberto and Rodriguez, Alex and Sun, Hanlin and Bianconi, Ginestra and Dalmonte, Marcello},
  title = {Non-parametric learning critical behavior in {I}sing partition functions: {PCA} entropy and intrinsic dimension},
  journal = {SciPost Physics Core},
  volume = {6},
  pages = {086},
  year = {2023},
  doi = {10.21468/SciPostPhysCore.6.4.086}
}

@article{bradde2017,
  author = {Bradde, Serena and Bialek, William},
  title = {{PCA} Meets {RG}},
  journal = {Journal of Statistical Physics},
  volume = {167},
  pages = {462--475},
  year = {2017},
  doi = {10.1007/s10955-017-1770-6}
}

@misc{qiu2026bounds,
  author        = {Qiu, Zhongpu},
  title         = {Upper and Lower Bounds for the Critical Point of the Three-Dimensional {I}sing Model},
  year          = {2026},
  eprint        = {2611.31872},
  archivePrefix = {arXiv},
  primaryClass  = {cond-mat.stat-mech}
}

\end{document}


\preprint{Supplemental Material}
\title{Supplemental Material for\\Reorganization of the Subleading Spectrum of Collective Fluctuations across Thermal Phase Transitions}
\author{Wei Liu}
\email{weiliu@xust.edu.cn}
\affiliation{%
	College of Sciences, Xi'an University of Science and Technology, Xi'an 710054, China
}%

\author{Fangfang Wang}
\affiliation{
	Department of Systems Science, Faculty of Arts and Sciences, Beijing Normal University, Zhuhai 519087, China 
}

\author{Jiashun Ji}
\affiliation{%
	College of Sciences, Xi'an University of Science and Technology, Xi'an 710054, China
}%

\author{Kai Qi}
\affiliation{2020 X-Lab, Shanghai Institute of Microsystems and Information Technology, Chinese Academy of Sciences, Shanghai 200050, China}

\author{Ying Tang}
\affiliation{Institute of Fundamental and Frontier Sciences, University of Electronic Science and Technology of China, Chengdu 611731, China} 

\author{Zengru Di}
\affiliation{
	Department of Systems Science, Faculty of Arts and Sciences, Beijing Normal University, Zhuhai 519087, China 
}%
\date{\today}
\maketitle
\tableofcontents

\section{Numerical ensembles and spectral construction}

\paragraph{Ising archives.} The main archive contains five independent replicates at $L=64,96,128,144,192,256$, with $M=5000$ configurations per temperature and $\delta T=0.02$ on $1.80\leq T\leq3.00$. A second archive resolves $2.10\leq T\leq2.70$ with $\delta T=0.005$ for $L=64,96,128,192,256$. A high-sample $L=128$ archive covers $1.80\leq T\leq3.00$ with $M=8000$ and $10000$. Parallel-tempering Glauber sampling and periodic boundaries were used throughout \cite{metropolis1953,glauber1963,hukushima1996,earl2005}. The exact critical temperature is $\Tc=2/\ln(1+\sqrt2)=2.2691853$. The symmetry analysis uses the same-configuration $L=128$ archive with $M=5000$ and a $0.05$ temperature grid.

\paragraph{Potts archives.} The four- and eight-state Potts archives contain the same six sizes and five independent replicates, with $M=5000$. The four-state grid contains 62 temperatures on $0.750\leq T\leq1.1465$ with $\delta T=0.0065$; the eight-state grid contains 62 temperatures on $0.700\leq T\leq0.822$ with $\delta T=0.002$. The exact transition temperatures are $\Tc=1/\ln(1+\sqrt q)$, namely $0.910239$ for $q=4$ and $0.744904$ for $q=8$ \cite{wu1982,baxter1973,cardy1980,lee1990}. Sampling uses parallel-tempering Glauber dynamics and periodic boundaries, as for Ising. The Potts spectra use the centered scalar configuration encoding of the frozen production analysis. Analyses of spectral-group nodes omit the first ten ranks to exclude global color-sector modes; the cross-model reconstruction analysis uses the common frozen subleading convention described in Sec.~V.

\paragraph{Covariance and Gram spectra.} For $M$ configurations of $N=L^2$ spins, the centered configuration matrix $X$ gives $\widehat g=XX^{\mathsf T}/M$. The equivalent Gram matrix $X^{\mathsf T}X/N$ has the same nonzero eigenvalues up to the reciprocal overall normalization. The archived arrays store Gram eigenvalues $\Sigma_k^2$. Normalized weights $w_k=\lambda_k/\sum_j\lambda_j$, logarithmic gaps $\ln\lambda_k-\ln\lambda_{k+1}$, adjacent-gap ratios, and entropies are invariant under this common factor. The empirical covariance rank is limited by the sample size and system dimension. The production validity mask excludes the final numerical zero introduced by Gram-trick rounding and retains the numerically resolved nonzero sector used by each observable. Consequently, the analysis does not interpret the mathematical zero eigenvalues of a rank-deficient empirical matrix as a resolved physical spectrum.

\section{Multibaseline opening and closure protocol}

For normalized adjacent differences $\delta_k=w_k-w_{k+1}$, the main-text ratio $Q(T,K)$ compares the largest gap in a retained window with its median spacing. The first ten ranks are omitted. The principal low- and high-temperature reference pair is $[1.86,2.04]$ and $[2.76,3.00]$. Six alternative pairs are used in the aggregate. The low-temperature alternatives are
\[
[1.80,1.92],\ [1.84,1.96],\ [1.88,2.00],\ [1.86,1.94],\ [1.82,1.98],\ [1.80,2.00],
\]
and the high-temperature alternatives are
\[
[2.76,2.88],\ [2.80,2.92],\ [2.84,2.96],\ [2.88,3.00],\ [2.84,2.92],\ [2.80,2.96].
\]
For multiplier $\mu$, opening is the first crossing of $\mu r_{\mathrm{lo}}$ requiring two consecutive temperature points, and closure is the last crossing of $\mu r_{\mathrm{hi}}$ with the same persistence rule. A prominence condition requires the peak in $2.00\leq T\leq2.60$ to exceed the corresponding opposite-side reference level. The multipliers are $1.3,1.5,1.7,2.0$.

Boundaries are extracted independently for each replicate and reference window. A window enters when at least four valid replicates are available. Replicate medians are combined across the six alternative windows by a second median. The effective-wavevector protocols are $\qeff=0.45,0.60,0.75,0.90$, with $0.60$ used as the central scale. For squared Fourier-shell radii $m_j$ with degeneracies $d_j$ and cumulative counts $N_j=\sum_{\ell\leq j}d_\ell$, the interpolated squared radius at cutoff $K$ is
\[
m_K=m_{j-1}+\frac{K-N_{j-1}}{d_j}(m_j-m_{j-1}),
\qquad N_{j-1}<K\leq N_j,
\]
and $\qeff=(2\pi/L)\sqrt{m_K}$. For a fixed target $q_0$, we select the first integer $K$ satisfying $\qeff(K,L)\geq q_0$. Thus $m_K$ is a shell-radius interpolation at cumulative mode count $K$, not the squared wavevector of one selected Fourier mode. The coordinate $\qeff$ maps a retained rank cutoff to a common rank-equivalent scale across sizes; it does not assert that the $K$th empirical Fisher eigenvector is a Fourier eigenmode. The retained $Q$ window spans ranks $11$--$K$. Table~\ref{tab:q06-cutoffs} gives the cutoffs used at the central scale.

\begin{table}[ht]
\centering
\caption{Integer rank cutoffs and realized effective wavevectors for the fixed-target $\qeff=0.60$ opening--closure analysis.}
\label{tab:q06-cutoffs}
\begin{tabular}{lrrrrrr}
\toprule
$L$ & 64 & 96 & 128 & 144 & 192 & 256\\
\midrule
$K$ & 122 & 272 & 482 & 598 & 1056 & 1888\\
$\qeff(K,L)$ & 0.600192 & 0.600081 & 0.600192 & 0.601443 & 0.600304 & 0.600130\\
\bottomrule
\end{tabular}
\end{table}

The primary finite-size fits use $T_Q(L)=T_Q(\infty)+A/L$ at $L=128,144,192,256$. For the updated boundary intervals and the width analysis, we use $10{,}000$ paired bootstrap draws \cite{efron1979}. At each size, five replicate indices are drawn with replacement and the same indices are applied to opening and closure, all six reference windows, and all spectral-scale and multiplier protocols. The complete median aggregation and finite-size fit are then repeated. Percentile $95\%$ intervals are computed for each boundary, and each width interval is obtained from closure minus opening within the same draw. Protocols fitted to these same resampled replicates are not independent measurements. Table~\ref{tab:q06} gives the central-scale extrapolations.

\begin{table}[ht]
\centering
\caption{Primary extrapolated opening and closure boundaries at $\qeff=0.60$. The finite-size range is the largest spread among $L=128,144,192,256$ across the four multipliers.}
\label{tab:q06}
\begin{tabular}{ccc}
\toprule
Multiplier $\mu$ & $T_Q^{\mathrm{open}}(\infty)$ & $T_Q^{\mathrm{close}}(\infty)$\\
\midrule
1.3 & 2.1174 & 2.7554\\
1.5 & 2.0800 & 2.6528\\
1.7 & 2.1359 & 2.6674\\
2.0 & 2.1590 & 2.5992\\
\midrule
Maximum finite-$L$ range & 0.04 & 0.06\\
\bottomrule
\end{tabular}
\end{table}

\begin{figure}[ht]
\centering
\includegraphics[width=0.92\textwidth]{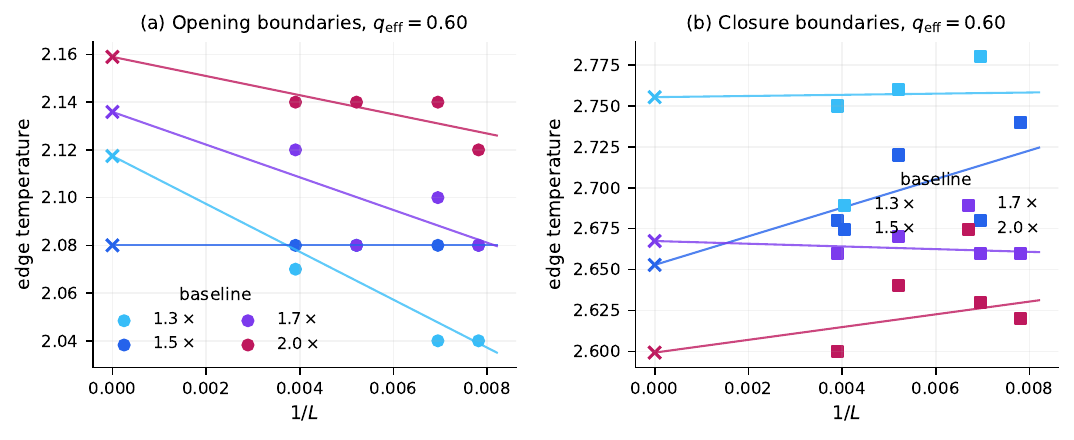}
\caption{Finite-size opening and closure boundaries at fixed $\qeff=0.60$ for four baseline multipliers. (a) Opening and (b) closure. Points are six-baseline medians at $L=128,144,192,256$; lines are $T(L)=T_\infty+A/L$ fits and crosses mark $T_\infty$.}
\label{fig:boundary-fss}
\end{figure}

At $\qeff=0.60$ and $\mu=1.5$, increasing the $L=128$ sample size from $M=8000$ to $10000$ shifts the aggregate opening from $2.12$ to $2.10$ and leaves closure at $2.70$. This check uses the same reference-window aggregation as the main archive.

\paragraph{Fit-form and size-window sensitivity.} Starting from the same aggregated size-resolved boundaries, we additionally fit
\[
T_Q(L)=T_Q(\infty)+A/L,\qquad
T_Q(L)=T_Q(\infty)+B/L^2,
\]
and
\[
T_Q(L)=T_Q(\infty)+A/L+B/L^2.
\]
Each form is applied both to all six sizes and to $L\geq128$ by unweighted least squares. This sensitivity analysis uses the archived aggregate boundary at each size; the replicate-bootstrap uncertainty analysis above remains attached to the primary $1/L$ protocol. There are four spectral scales, four multipliers, two size windows, three fit forms, and two boundaries, giving $192$ boundary fits and $96$ paired width estimates
\[
\Delta T_Q(\infty)=T_Q^{\mathrm{close}}(\infty)-T_Q^{\mathrm{open}}(\infty).
\]
All $96$ widths are positive. Table~\ref{tab:q-sensitivity} summarizes their distribution over the $16$ spectral-scale--multiplier combinations for each fit choice. The global minimum, median, and maximum widths are $0.062972$, $0.543274$, and $0.768951$, respectively. At $\qeff=0.60$, the $24$ estimates range from $0.272832$ to $0.691145$.

\begin{table}[ht]
\centering
\caption{Sensitivity of the extrapolated Q-window width to fit form and size window. Each row summarizes 16 combinations of $\qeff$ and $\mu$. Values are temperatures in the Ising units used in the main text.}
\label{tab:q-sensitivity}
\begin{tabular}{llccc}
\toprule
Size window & Fit form & Minimum & Median & Maximum\\
\midrule
$L\geq128$ & $1/L$          & 0.401282 & 0.534744 & 0.717436\\
$L\geq128$ & $1/L+1/L^2$    & 0.062972 & 0.348077 & 0.768951\\
$L\geq128$ & $1/L^2$        & 0.409673 & 0.568088 & 0.727735\\
All six    & $1/L$          & 0.392594 & 0.594655 & 0.747071\\
All six    & $1/L+1/L^2$    & 0.395759 & 0.534111 & 0.706381\\
All six    & $1/L^2$        & 0.410557 & 0.607835 & 0.753337\\
\bottomrule
\end{tabular}
\end{table}

Paired bootstrap analysis gives strictly positive width-interval lower bounds for $81$ of the $96$ protocols and for $20$ of the $24$ central-scale protocols. All $16$ primary four-size $1/L$ protocols exclude zero. Table~\ref{tab:paired-fss-summary} separates the fit choices, and Table~\ref{tab:q06-paired} reports the central primary intervals.

\begin{table}[ht]
\centering
\caption{Paired-bootstrap width summary by fit choice. The interval columns are medians over the 16 spectral-scale--multiplier protocols of the lower and upper $95\%$ endpoints. ``Positive lower'' counts protocols whose lower endpoint is strictly positive; ``Central positive'' gives the corresponding count among the four $\qeff=0.60$ protocols. These are sensitivity summaries, not independent-tests counts.}
\label{tab:paired-fss-summary}
\begin{tabular}{llcccc}
\toprule
Size window & Fit form & Median lower & Median upper & Positive lower & Central positive \\
\midrule
All six & $1/L$ & 0.528334 & 0.641171 & 16/16 & 4/4 \\
All six & $1/L^2$ & 0.567669 & 0.634505 & 16/16 & 4/4 \\
All six & $1/L+1/L^2$ & 0.397233 & 0.698381 & 16/16 & 4/4 \\
$L\geq128$ & $1/L$ & 0.403462 & 0.656808 & 16/16 & 4/4 \\
$L\geq128$ & $1/L^2$ & 0.491540 & 0.633606 & 16/16 & 4/4 \\
$L\geq128$ & $1/L+1/L^2$ & $-0.140944$ & 0.943357 & 1/16 & 0/4 \\
\bottomrule
\end{tabular}
\end{table}

\begin{table}[ht]
\centering
\caption{Central-scale primary four-size $1/L$ extrapolations with paired replicate-bootstrap $95\%$ intervals. Widths are computed within the same draw as the two boundaries.}
\label{tab:q06-paired}
\begin{tabular}{cccc}
\toprule
$\mu$ & Opening & Closure & Width \\
\midrule
1.3 & $2.1174\ [2.0044,2.1944]$ & $2.7554\ [2.6785,2.8826]$ & $0.6379\ [0.5369,0.7867]$ \\
1.5 & $2.0800\ [2.0500,2.1621]$ & $2.6528\ [2.5609,2.7844]$ & $0.5728\ [0.4044,0.6733]$ \\
1.7 & $2.1359\ [2.0903,2.1826]$ & $2.6674\ [2.5810,2.7969]$ & $0.5315\ [0.4390,0.6421]$ \\
2.0 & $2.1590\ [2.0969,2.1969]$ & $2.5992\ [2.5377,2.6664]$ & $0.4403\ [0.3908,0.5190]$ \\
\bottomrule
\end{tabular}
\end{table}

At fixed size, the aggregated boundaries preserve the expected threshold ordering. At $\qeff=0.60$, opening at $\mu=1.3$ is no later than at $\mu=1.5$ for every size, and closure at $\mu=1.5$ is no earlier than at $\mu=1.7$. Small reversals among extrapolated point estimates arise from independent finite-size fits with different slopes: opening has $A=-10.043$ at $\mu=1.3$ and $A\simeq0$ at $\mu=1.5$, while closure has $A=8.743$ at $\mu=1.5$ and $A=-0.827$ at $\mu=1.7$. Temperature-grid quantization and four-size fits can therefore produce crossings of extrapolated point estimates even when each finite-size series remains ordered. The paired intervals in Table~\ref{tab:q06-paired} quantify their statistical overlap.

The largest model dependence occurs for $1/L+1/L^2$ using only the four largest sizes, where each boundary fit has three parameters and just one residual degree of freedom. Only one of these $16$ protocols has a positive width-interval lower bound. The global minimum point estimate, $0.062972$ at $\qeff=0.45$ and $\mu=1.5$, has interval $[-0.461783,0.922669]$. At $\qeff=0.60$ and $\mu=2.0$, this fit gives opening $2.055944$, closure $2.328776$, and width $0.272832$ with interval $[-0.140350,0.677972]$, whereas the primary $1/L$ fit gives width $0.440256$. We therefore retain the one-correction $1/L$ analysis as primary, treat the alternative one-correction and six-size fits as sensitivity support, and regard the four-size two-correction fits as exploratory. The complete sensitivity set tests protocol dependence without assigning every fit equal evidential weight or claiming a universal finite-size exponent.

\section{Gap-entropy derivative landmarks}

The entropy calculation uses $K=2001$ and gaps $g_k=\ln\lambda_k-\ln\lambda_{k+1}$ for $k=2,\ldots,K-1$. After normalization $\pi_k=g_k/\sum_jg_j$, $\Hg=-\sum_k\pi_k\ln\pi_k$. Each fine-grid replicate is fitted with a cubic smoothing spline whose smoothing parameter is selected by generalized cross-validation (GCV) \cite{reinsch1967,craven1978}. On the low-temperature branch of the entropy minimum, $T_H^{\mathrm{open}}$ is the minimum of $d\Hg/dT$; on the high-temperature branch, $T_H^{\mathrm{close}}$ is its maximum. These are extrema of the temperature derivative, not a direct search for zeros of $d^2\Hg/dT^2$. Table~\ref{tab:entropy} summarizes the per-replicate means and standard deviations. The reported thermodynamic estimates are inverse-variance-weighted linear $1/L$ extrapolations using $L=128,192,256$ for the fine-grid archive, with the $L=144$ coarse-grid size not entering this fit.

\begin{table}[ht]
\centering
\caption{Gap-entropy derivative landmarks from GCV smoothing splines on the $\delta T=0.005$ archive. Uncertainties are standard deviations over five replicates.}
\label{tab:entropy}
\begin{tabular}{ccc}
\toprule
$L$ & $T_H^{\mathrm{open}}$ & $T_H^{\mathrm{close}}$\\
\midrule
64  & $2.237\pm0.004$ & $2.404\pm0.029$\\
96  & $2.245\pm0.003$ & $2.366\pm0.014$\\
128 & $2.249\pm0.001$ & $2.340\pm0.008$\\
192 & $2.251\pm0.001$ & $2.321\pm0.002$\\
256 & $2.251\pm0.001$ & $2.315\pm0.001$\\
\bottomrule
\end{tabular}
\end{table}

Resampling the five archived per-replicate landmark readings and repeating the weighted $1/L$ fit $10{,}000$ times gives $T_H^{\mathrm{open}}(\infty)=2.254$ with a method-internal 95\% bootstrap interval $[2.252,2.256]$, and $T_H^{\mathrm{close}}(\infty)=2.292$ with interval $[2.287,2.297]$. This bootstrap resamples the existing landmark readings; it does not rerun GCV smoothing for every bootstrap draw. The intervals therefore quantify replicate and extrapolation resampling, not smoothing-method uncertainty.

\begin{table}[ht]
\centering
\caption{Method dependence of the $L=128$ entropy landmarks at $K=2001$. ``Raw difference'' uses central differences without smoothing; ``Bernstein'' uses the archived Bernstein/B\'ezier smoothing pipeline. Entries are means and standard deviations over five replicates.}
\label{tab:entropy-methods}
\begin{tabular}{lcc}
\toprule
Method & $T_H^{\mathrm{open}}$ & $T_H^{\mathrm{close}}$\\
\midrule
GCV smoothing spline & $2.249\pm0.001$ & $2.340\pm0.008$\\
Bernstein smoothing  & $2.243\pm0.002$ & $2.355\pm0.003$\\
Raw central difference & $2.252\pm0.007$ & $2.348\pm0.019$\\
\bottomrule
\end{tabular}
\end{table}

All three methods retain distinct fastest-decrease and fastest-increase stages, but their positions differ, particularly for closure (Table~\ref{tab:entropy-methods}). Their full landmark ranges at $L=128$ are $0.0095$ for opening and $0.0153$ for closure. In an additional scan of the $L=128$ five-replicate mean curve over the tabulated smoothing-parameter grid, the minimum-GCV grid point is $\lambda=5.623413\times10^{-7}$, giving opening $2.252$ and closure $2.326$. Opening remains within one temperature-grid step of that value for $10^{-16}\leq\lambda\leq3.162278\times10^{-6}$, whereas the corresponding one-grid-step closure plateau contains only $\lambda=5.623413\times10^{-7}$. Including this scan gives a closure range of $0.0290$. Thus the two-stage trend is robust, while the closure position is more sensitive to smoothing. These $L=128$ ranges quantify method sensitivity and are not propagated into the thermodynamic-extrapolation intervals above. We use the landmarks as correspondence diagnostics rather than exact anchors.

The nesting test compares each pair of entropy landmarks with all Q-windows at the same finite size and compares the two extrapolated entropy positions with all extrapolated Q-windows across $\qeff=0.45,0.60,0.75,0.90$ and the four multipliers in the primary $1/L$ protocol. No temperature matching is imposed in either comparison. The nesting statement is not extended automatically to the additional fit-form sensitivity set in Sec.~II.

\section{Symmetry and surrogate diagnostics}

The structure-factor calculation uses periodic Fourier wavevectors on the $L=128$ grid. Exact $D_4$ operations generate generic orbits of sizes four and eight and special high-symmetry orbits of sizes one and two. The explicit $L=128$ enumeration contains $2$ orbits of size one, $1$ of size two, $189$ of size four, and $1953$ of size eight. Orbit coverage is measured within ranks $k\leq201$ by the fraction of positions belonging to complete orbit blocks. Inter-orbit spectral gaps are logarithmic spacings between consecutive complete blocks.

The lag-4 diagnostic uses gaps $2\leq k\leq201$. A rolling-median trend with a neighborhood of twenty ranks is removed before calculating the normalized autocorrelation. For the resulting mean-subtracted sequence $x_k$, $r_\ell=\sum_kx_kx_{k+\ell}/\sum_kx_k^2$. A permutation sequence supplies the reference. Four Gaussian random-field surrogates use the measured $S(q)$ as their power spectrum and the same sample size $M=5000$ as the Fisher archive. Each realization is generated from real white noise by Fourier transformation, multiplication by $\sqrt{S(q)}$, and inverse transformation to a real field, followed by the same Gram-eigenvalue construction. The Fisher and surrogate spectra use the same rank window, detrending, and autocorrelation implementation. At $T=2.30$, the four surrogate values are $0.4222,0.4016,0.3790,0.4035$; their mean is $0.401575$ and the plotted $\pm0.017689$ is the sample standard deviation with denominator $n-1$, not the standard error. The surrogate spectra retain the measured two-point function and finite-sample eigenvalue broadening while containing no higher-point configuration statistics. Reproduction of a rank statistic by these surrogates shows that two-point structure and finite-sample statistics are sufficient to generate that feature; it does not show that all empirical Fisher-spectrum features are determined by two-point correlations or that the surrogate and Fisher curves are equivalent.

\paragraph{Hermitian-compressed structure-factor check.} To isolate the effect of conjugate degeneracy at the level of the theoretical two-point spectrum, we average $S(\mathbf q)$ and $S(-\mathbf q)$, retain one value per conjugacy class, sort the compressed spectrum, and repeat the same detrended gap-autocorrelation calculation. Table~\ref{tab:hermitian} compares the original and compressed lag-2 and lag-4 correlations in the critical window. After compression, lag-4 correlations remain at some temperatures, but there is no consistent $r_4>r_2$ ordering across the window. This check concerns $S(q)$ alone: finite-sample empirical Fisher eigenvectors are not assigned individual wavevectors, and no Hermitian compression is imposed on their measured spectrum. The lag-4 feature is therefore used as a combined statistical diagnostic, not as evidence that the structure-factor-only model independently establishes a universal four-period mechanism.

\begin{table}[ht]
\centering
\caption{Original and Hermitian-compressed structure-factor gap correlations at $L=128$.}
\label{tab:hermitian}
\begin{tabular}{ccccc}
\toprule
$T$ & Original $r_2$ & Original $r_4$ & Compressed $r_2$ & Compressed $r_4$\\
\midrule
2.20 & 0.148917 & 0.330708 & 0.135071 & $-0.015631$\\
2.25 & 0.060023 & 0.355991 & 0.137595 & 0.221687\\
2.30 & 0.267900 & 0.300465 & 0.357539 & 0.187152\\
2.35 & 0.163045 & 0.235256 & 0.145774 & 0.160755\\
2.40 & 0.286891 & 0.296148 & 0.016429 & 0.206107\\
2.45 & 0.092057 & 0.346509 & 0.068347 & 0.147249\\
\bottomrule
\end{tabular}
\end{table}

\paragraph{Finite-sample logarithmic scales.} For a generic complex Fourier mode, the two real quadratures give an approximate logarithmic sample-power variance $1/M$ in the Gaussian large-$M$ limit; for a self-conjugate real mode, the corresponding scale is $2/M$. The associated standard-deviation scales at $M=5000$ are therefore $1/\sqrt{M}=0.014142$ and $\sqrt{2/M}=0.020000$. These are approximate statistical scales for different mode types, not a single strict uncertainty bound or a statistical significance threshold for every inter-orbit spectral gap. The gray band in main-text Fig.~3(c) spans them as a heuristic resolution reference. The matched-depth Gaussian surrogates provide empirical calibration for sampled spectra and gap correlations; no surrogate distribution of inter-orbit spectral gaps is used to assign a significance level.

\paragraph{Same-temperature power-law comparison.} The power-law comparison fits $\lambda_k\propto k^{-\alpha}$ over ranks $10$--$500$. At the common temperature $T=2.30$, it gives $\alpha=0.826729$ for the Fisher archive and $\alpha=0.827022$ for the Gaussian surrogate. These are finite-window spectral exponents rather than estimates of the asymptotic critical exponent $(2-\eta)/2$.

\section{Spectral-reconstruction coordinates and cross-model protocol}

\paragraph{Uniform three-system reconstruction coordinate.} The main-text comparison uses the log-width implementation of the peak-to-floor contour construction. Using the normalized weights $w_k=\lambda_k/\sum_j\lambda_j$,
\begin{equation}
 W_K(T)=\operatorname{std}_{2\leq k\leq K}\left[\ln w_k(T)\right].
\end{equation}
Renormalizing $w_k$ within $2\leq k\leq K$ only adds a $T$-dependent constant to each retained logarithm and therefore leaves this standard deviation unchanged.
The high-temperature floor $W_{K,\infty}$ and the maximum $W_K(T_{\mathrm{peak}})$ define
\begin{equation}
 C_K(T)=\frac{W_K(T)-W_{K,\infty}}{W_K(T_{\mathrm{peak}})-W_{K,\infty}}.
\end{equation}
The contour levels are $C=0.5,0.2,0.1$, and $K=20,50,100,200,500,1000,2000,4000$. The same Fourier-shell mapping, six sizes, and five-replicate aggregation are used for Ising, four-state Potts, and eight-state Potts. The floor $W_{K,\infty}$ is the median of the last six temperature points, and $T_{\mathrm{peak}}$ locates the maximum of $W_K$ on the full archived temperature grid without a separate critical-side restriction. The subscript $\infty$ denotes this operational high-temperature floor. For each contour, the first post-peak downward crossing is linearly interpolated between adjacent temperatures independently for each replicate before aggregation. The opening--closure analysis first fixes a target $\qeff$ and determines $K(L)$, whereas the reconstruction analysis evaluates the fixed $K$ list above and subsequently maps each $(K,L)$ pair to $\qeff(K,L)$ for plotting and fitting. Reduced offsets are $\tau_{\mathrm{relax}}=(\Trelax-\Tc)/\Tc$.

The scale-dispersion index is $\Sigma_{\mathrm{sync}}=\operatorname{std}_{q}[\tau_{\mathrm{relax}}(q)]$ over the common interval $0.25\leq q\leq0.88$ after linear interpolation onto a shared wavevector grid. Across-size spread reduction compares the spread at fixed $K$ with the spread at fixed $\qeff$. Matched-scale offsets use $0.30\leq q\leq0.60$.

\paragraph{Crossover fits and correlation-length matching.} The reconstruction temperatures are fitted with
\begin{equation}
 \Delta T_{\mathrm{relax}}(q)=D_C\frac{(q/q_{\times,C})^{\gamma_C}}
 {1+(q/q_{\times,C})^{\gamma_C}},
 \label{eq:sm-crossover}
\end{equation}
where $\gamma_C$ is the contour-dependent low-wavevector asymptotic exponent, $D_C$ is the high-wavevector saturation, and $q_{\times,C}$ is the fitted half-saturation wavevector satisfying $\Delta T_{\mathrm{relax}}(q_{\times,C})=D_C/2$. It parametrizes the measured scale-dependent reconstruction and is not a direct determination of a universal critical exponent. Ising and four-state Potts use the same six sizes, eight truncations, positive-replicate-mean selection, and replicate-standard-deviation weighting with the same $10^{-4}$ floor. The fitted interval is $0.054191\leq q\leq3.963635$. All $48$ size--truncation points enter except one nonpositive four-state Potts point at $C=0.5$, giving $47$ points there. Thus $\gamma_C$ is the low-wavevector asymptote of the common full-range crossover fit, not a separately chosen low-$q$ fit. Table~\ref{tab:crossover} gives the parameters used in the main text. Leaving out one Ising size at a time gives crossover-fit RMSE values of approximately one temperature-grid interval.

The four-state Potts critical point has a marginal operator and logarithmic corrections \cite{cardy1980,wu1982}. The existing exploratory fit $\Delta T=a q^{3/2}[\ln(b/q)]^c$ for $q<0.25$ drives $c$ to its imposed upper bound $c=2$ at all three contours and gives no lower AIC than the plain power law. It therefore does not separately resolve a logarithmic-correction exponent. We retain the common crossover results as contour-dependent effective exponents and do not adjust the fitted interval to approach $1/\nu=3/2$. As an independent matching diagnostic, the coefficient of variation of $q/\tau_{\mathrm{relax}}$ over the low-wavevector Ising regime is $0.11$--$0.13$ across the contours. For four-state Potts, the corresponding coefficient of variation of $q/\tau_{\mathrm{relax}}^{2/3}$ is $0.15$--$0.16$. Here $\tau_{\mathrm{relax}}$ is a reduced temperature offset, not a dynamical time; the matching relation is a leading power law whose finite-scale effective exponents may include logarithmic corrections for four-state Potts. These diagnostics are consistent with correlation-length matching but do not uniquely derive the fan from that mechanism.

\begin{table}[ht]
\centering
\caption{Saturating-crossover parameters from the uniform $W_K$ analysis. Uncertainties of $\gamma_C$ are fit uncertainties; RMSE is evaluated for $\Delta T_{\mathrm{relax}}$.}
\label{tab:crossover}
\begin{tabular}{llcccr}
\toprule
System & $C$ & $D_C$ & $q_{\times,C}$ & $\gamma_C$ & RMSE\\
\midrule
Ising & 0.5 & 0.555016 & 0.848539 & $0.831087\pm0.084798$ & 0.022218\\
Ising & 0.2 & 0.613522 & 0.277975 & $1.045557\pm0.074665$ & 0.026123\\
Ising & 0.1 & 0.651997 & 0.162349 & $1.084358\pm0.063746$ & 0.023613\\
Four-state Potts & 0.5 & 0.130551 & 1.201562 & $1.136327\pm0.094789$ & 0.005531\\
Four-state Potts & 0.2 & 0.185494 & 0.589569 & $1.230499\pm0.067709$ & 0.007905\\
Four-state Potts & 0.1 & 0.200267 & 0.357416 & $1.335528\pm0.069903$ & 0.008343\\
\bottomrule
\end{tabular}
\end{table}

\paragraph{Alternative Ising entropy-deficit analysis.} For comparison with the earlier Ising analysis, we also define the entropy deficit $\Bg=1-\Hg/\ln n$, where $n$ is the number of gaps. This alternative construction uses $K=101,201,501,1001,2001$, takes $\Bg^\infty$ as the median over the last six temperature points, and normalizes the floor-subtracted deficit by its peak amplitude. The first high-temperature crossing is obtained per replicate and then median-aggregated. Linear interpolation over the five truncations gives $\Trelax$ at common wavevectors $0.284,0.366,0.448,0.530,0.611$ for $L=128,144,192,256$.

A direct finite-window fit $\tau_{\mathrm{relax}}=A_Cq^{p}$ over these twenty size--wavevector points gives Table~\ref{tab:bg-fits}. At $C=0.1$, the ratio $q/\tau_{\mathrm{relax}}$ has median $3.998429$ and coefficient of variation $0.114894$. These exponents describe only the intermediate common window $0.284\leq q\leq0.611$. In particular, $p=0.626$ at $C=0.1$ is an effective finite-window fit, not the low-wavevector crossover asymptote in Table~\ref{tab:crossover}, and is not directly compared with the Potts crossover exponents.

\begin{table}[ht]
\centering
\caption{Alternative Ising $\Bg$ analysis: direct logarithmic fits over the intermediate common wavevector window.}
\label{tab:bg-fits}
\begin{tabular}{ccccc}
\toprule
$C$ & $A_C$ & $p$ & $R^2$ & Number of points\\
\midrule
0.5 & 0.052639 & 0.216252 & 0.090616 & 20\\
0.2 & 0.122015 & 0.483168 & 0.517540 & 20\\
0.1 & 0.188020 & 0.626419 & 0.863398 & 20\\
\bottomrule
\end{tabular}
\end{table}

\section{Additional Potts opening, closure, and spectral-node results}

\subsection{Legacy fixed-$K$ threshold extrapolation}

The earlier three-system threshold analysis used $K=4000$, a $1.5\times$ baseline, a $1/L$ fit, and then a $K$ extrapolation. Its fixed-$K$ construction differs from the main-text multibaseline analysis at fixed $\qeff$ and is retained here as a cross-model comparison of the band-like spectral morphology.

\begin{figure}[ht]
\centering
\includegraphics[width=0.98\textwidth]{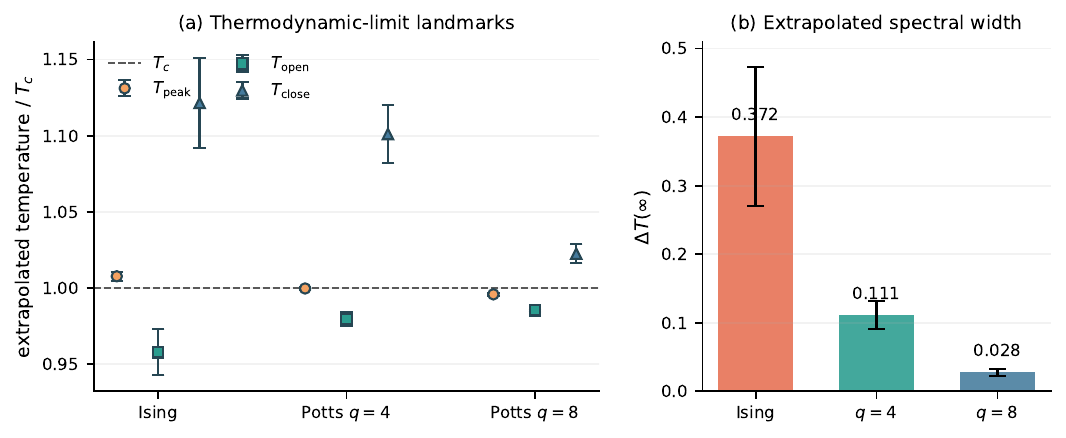}
\caption{Legacy fixed-$K$ threshold extrapolations across Ising, four-state Potts, and eight-state Potts. (a) Peak, opening, and closure temperatures normalized by $\Tc$; error bars are five-replicate standard errors. (b) Extrapolated spectral width $\Delta T(\infty)=T_{\mathrm{close}}(\infty)-T_{\mathrm{open}}(\infty)$. The peak remains near $\Tc$, while the width decreases from Ising to four-state Potts and is narrowest for the first-order eight-state model.}
\label{fig:legacy-potts}
\end{figure}

\begin{table}[ht]
\centering
\caption{Legacy fixed-$K$ threshold temperatures with five-replicate standard errors. These values belong to the sequential $1/L$-then-$1/K$ protocol shown in Fig.~\ref{fig:legacy-potts}.}
\label{tab:legacy-potts}
\begin{tabular}{lccccc}
\toprule
System & $\Tc$ & $T_{\mathrm{peak}}(\infty)$ & $T_{\mathrm{open}}(\infty)$ & $T_{\mathrm{close}}(\infty)$ & $\Delta T(\infty)$\\
\midrule
Ising & 2.269 & $2.2862\pm0.0070$ & $2.1728\pm0.0345$ & $2.5447\pm0.0676$ & $0.3718\pm0.1013$\\
Potts $q=4$ & 0.910 & $0.9096\pm0.0008$ & $0.8912\pm0.0042$ & $1.0020\pm0.0174$ & $0.1108\pm0.0205$\\
Potts $q=8$ & 0.745 & $0.7418\pm0.0006$ & $0.7340\pm0.0006$ & $0.7617\pm0.0047$ & $0.0277\pm0.0052$\\
\bottomrule
\end{tabular}
\end{table}

\subsection{Shared-node representation of the spectral evolution}

A complementary piecewise-linear analysis tracks three nodes $\tau_1,\tau_2,\tau_3$ in the evolution of multiple spectral lines. It uses five spectral windows and all six sizes. The central node $\tau_2$ describes the expansion-to-contraction crossover and is robust in four of five windows for four-state Potts and in all five windows for eight-state Potts. Its plateau values are $0.9125$ and $0.746$, respectively, both within the temperature-grid neighborhood of $\Tc$.

The first node is less universal. For four-state Potts, $\tau_1$ forms a platform with median $0.8865$, close to the independent geometric landmark $T_{\mathrm{ind}}\simeq0.880$. For eight-state Potts, the narrow low-temperature archive makes $\tau_1$ window dependent. The third node $\tau_3$ is window dependent for both Potts models, consistent with a spatially sequential rather than simultaneous closure.

\begin{figure}[ht]
\centering
\includegraphics[width=0.99\textwidth]{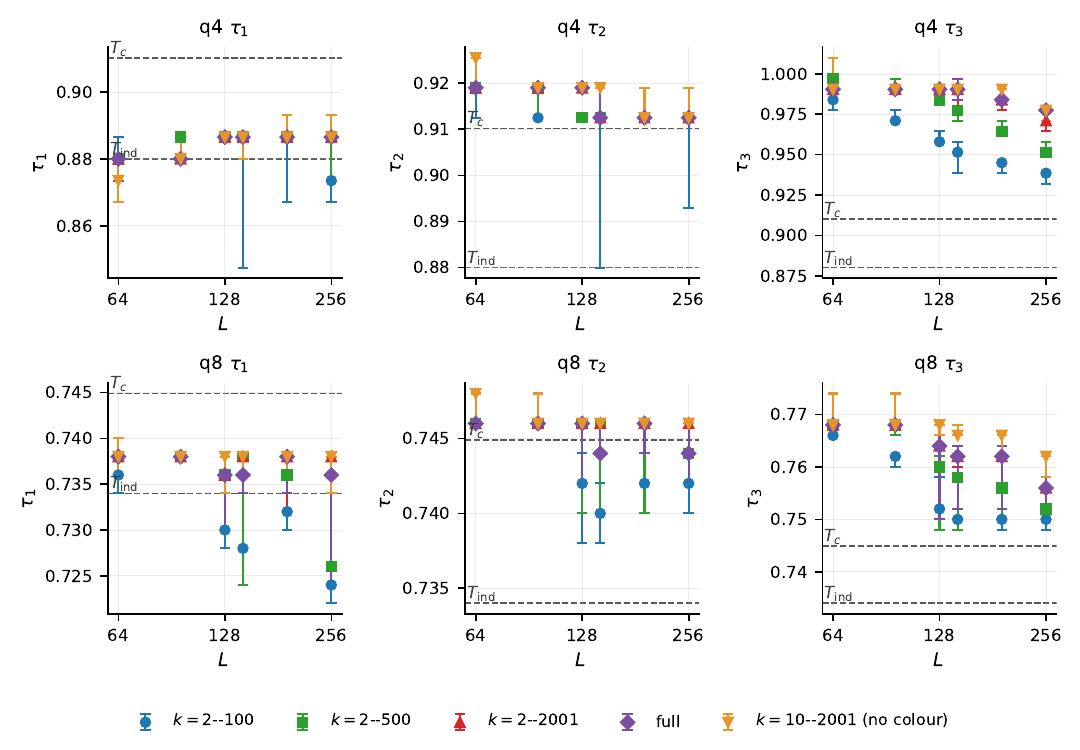}
\caption{Shared-node temperatures for four-state (upper row) and eight-state (lower row) Potts models. Symbols denote spectral windows; error bars show replicate ranges. The central node $\tau_2$ remains close to $\Tc$ across sizes. The first and third nodes display the window dependence summarized in the text.}
\label{fig:potts-nodes}
\end{figure}

Excluding the first ten ranks changes Potts node readings by at most one to two temperature steps and leaves the robustness assignments unchanged. In particular, the eight-state $\tau_2$ remains robust in all five windows after removing the color sector.

\section{Additional Potts spectral-reconstruction results}

For four-state Potts, the scale-dependent log-width $W_K$ analysis reduces across-size spread by $2.8\times$, $3.7\times$, and $3.9\times$ at $C=0.5,0.2,0.1$. The corresponding reductions for eight-state Potts are $2.6\times$, $3.9\times$, and $4.2\times$. Thus both models possess a common $\qeff$ organization; their distinction lies in the amplitude and scale dependence of the reconstruction.

The crossover parameters for both continuous systems are collected in Table~\ref{tab:crossover}. The four-state exponents exceed the Ising values at every contour level. An independent robust log-width observable, $R_K=Q_{90}(\ln w_k)-Q_{10}(\ln w_k)$, gives $p=1.428\pm0.035$ at $C=0.1$ for four-state Potts. Finite-wavevector fits lie below the asymptotic $1/\nu=3/2$ expectation; the present analysis does not separately determine a logarithmic-correction exponent.

At $C=0.5$ and matched wavevectors $0.30\leq q\leq0.60$, the reduced reconstruction offsets are $0.078$--$0.117$ for Ising, $0.026$--$0.051$ for four-state Potts, and $0.008$--$0.015$ for eight-state Potts. For eight-state Potts, the mean matched-scale offset decreases from $0.0154$ at $L=64$ to $0.0075$ at $L=256$. No critical exponent is assigned to this first-order system; its defining result is the compressed, nearly scale-synchronized reconstruction shown in the main text.

The earlier $B_g$-based $T_{\mathrm{end}}$ audit applied an amplitude-SNR gate and left eight-state Potts at $L=256$ without a valid $K$ for that observable. That gate belongs to the entropy-deficit analysis and does not enter the present $W_K$ contour construction. All five $L=256$ replicates give positive $C=0.5$ crossings at $q=0.309$ and $0.438$, with matched-scale mean offset $0.00754$. Removing $L=256$ changes $\Sigma_{\mathrm{sync}}$ at $C=0.5$ from $0.0043906$ to $0.0044307$; the compressed, nearly synchronized reconstruction is therefore insensitive to this size.

\section{Three-dimensional Ising spectral reorganization}
\label{sec:3d-ising}

\begin{figure}[ht]
\centering
\includegraphics[width=0.98\textwidth]{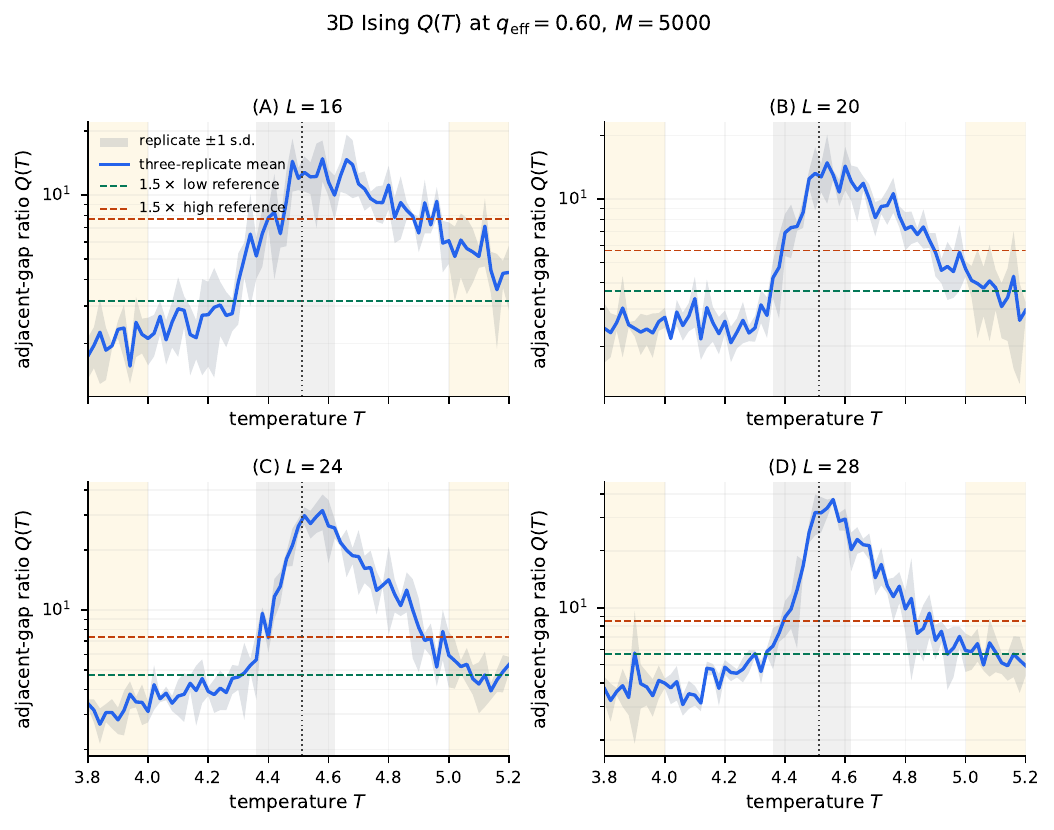}
\caption{Adjacent-gap ratio $Q(T)$ for the three-dimensional Ising model at $\qeff=0.60$ and $M=5000$. Panels (a)--(d) show $L=16,20,24,28$. Curves show the three-replicate mean; shaded regions indicate one replicate standard deviation. Horizontal reference levels are multiplied by the threshold factor used to determine opening and closure.}
\label{fig:3d-q-replicates}
\end{figure}

To test whether the opening--closure organization extends beyond two dimensions, we analyze the three-dimensional Ising model. The analysis uses system sizes $L=16,20,24,28$ and $M=5000$ configurations per temperature, with three independent replicates. The adjacent-gap ratio is evaluated at the central effective scale $\qeff=0.60$. Figure~\ref{fig:3d-q-replicates} shows the temperature-dependent ratio for each size, together with the three-replicate mean, replicate standard deviation, and the low- and high-temperature reference levels multiplied by the threshold factor $\mu$.

The model is defined on a simple-cubic lattice with
nearest-neighbor ferromagnetic interactions,
\[
H=-J\sum_{\langle ij\rangle}s_i s_j,
\qquad s_i=\pm1,
\]
with periodic boundary conditions and zero external field.
The empirical covariance spectrum is obtained from the
sample-space Gram matrix, which shares its nonzero
eigenvalues with the site-space covariance matrix.

\begin{figure}[ht]
\centering
\includegraphics[width=0.98\textwidth]{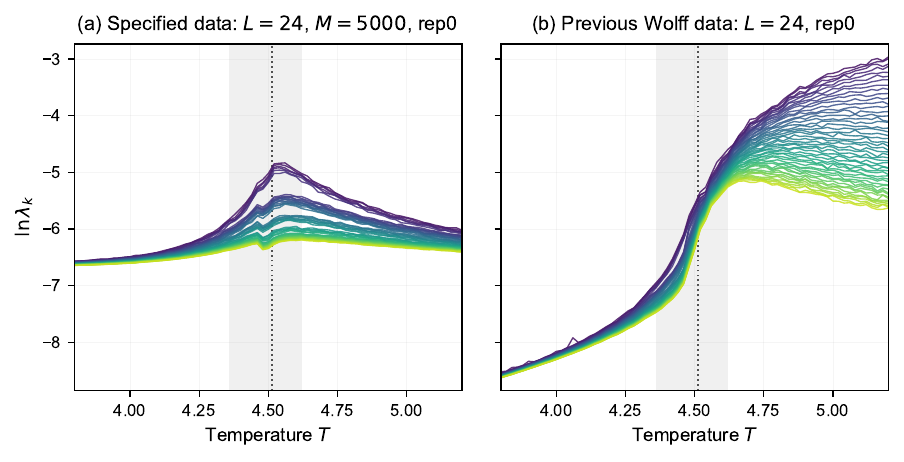}
\caption{Rank-resolved eigenvalue spectra for the three-dimensional Ising model at $L=24$, showing $\ln\lambda_k$ for ranks $2$--$50$. (a) Specified dataset with $M=5000$ configurations, replicate 0. (b) Previously generated Wolff dataset, replicate 0. The shaded region and vertical reference line are reproduced from the supplied comparison figure.}
\label{fig:3d-spectrum-comparison}
\end{figure}

For a direct view of the rank-resolved spectrum, Fig.~\ref{fig:3d-spectrum-comparison} compares $\ln\lambda_k$ for ranks $2$--$50$ at $L=24$ between the specified $M=5000$ dataset (replicate 0) and the previously generated Wolff dataset (replicate 0). The two panels show the spectral profiles obtained from these data sources over the same temperature range. Their different temperature dependences indicate that this comparison serves as a data-source comparison rather than evidence of quantitative agreement between the two datasets.

\begin{figure}[ht]
\centering
\includegraphics[width=0.98\textwidth]{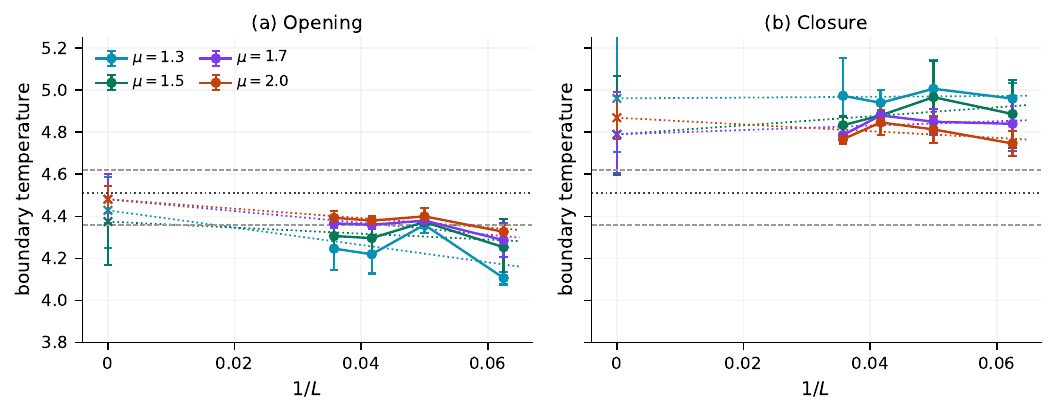}
\caption{Finite-size opening and closure temperatures for the three-dimensional Ising model at $\qeff=0.60$. Panels (a) and (b) show opening and closure, respectively, for $\mu=1.3,1.5,1.7,2.0$. Error bars denote the standard deviation across three replicates. The horizontal shaded band marks the rigorous critical-temperature bounds established by Qiu~\cite{qiu2026bounds}.}
\label{fig:3d-boundary-robustness}
\end{figure}

The opening and closure temperatures are determined
using the same baseline-referenced threshold-crossing
logic as in Sec.~II, with reference levels evaluated
from the three-dimensional Ising data. The four
threshold multipliers are $\mu=1.3,1.5,1.7,2.0$. The size-dependent boundaries are shown in Fig.~\ref{fig:3d-boundary-robustness}; the error bars represent the standard deviation across the three replicates. The thermodynamic-limit estimates obtained from finite-size extrapolations are listed in Table~\ref{tab:3d-boundaries}. For all four threshold multipliers, the extrapolated opening temperature is lower than the corresponding closure temperature, yielding a positive reorganization width,
$\Delta T_\infty=T_{\mathrm{close}}(\infty)-T_{\mathrm{open}}(\infty)$.
These widths range from $0.309$ to $0.532$, demonstrating a finite opening--closure interval across all four threshold protocols.

The extrapolated opening temperatures, $4.375$--$4.482$, all lie within the rigorous critical-temperature bounds
$4.3594<T_c<4.6206$ established by Qiu~\cite{qiu2026bounds}, whereas all closure temperatures, $4.790$--$4.961$, lie above the upper bound. Thus, within the tested threshold protocols, the opening boundaries fall inside the rigorous bounds, while closure extends into the rigorously identified high-temperature disordered phase. This comparison locates the extrapolated boundary estimates relative to the rigorous bounds; it neither determines the exact $T_c$ nor implies that the entire bounded interval is a thermodynamic critical region.

\begin{table}[ht]
\centering
\caption{Extrapolated opening and closure temperatures for the three-dimensional Ising model at $\qeff=0.60$. The reorganization width is $\Delta T_\infty=T_{\mathrm{close}}(\infty)-T_{\mathrm{open}}(\infty)$.}
\label{tab:3d-boundaries}
\begin{tabular}{cccc}
\toprule
$\mu$ & $T_{\mathrm{open}}(\infty)$ & $T_{\mathrm{close}}(\infty)$ & $\Delta T_\infty$\\
\midrule
1.3 & 4.429 & 4.961 & 0.532\\
1.5 & 4.375 & 4.790 & 0.415\\
1.7 & 4.481 & 4.790 & 0.309\\
2.0 & 4.482 & 4.869 & 0.388\\
\bottomrule
\end{tabular}
\end{table}

\begin{figure}[ht]
\centering
\includegraphics[width=\textwidth]{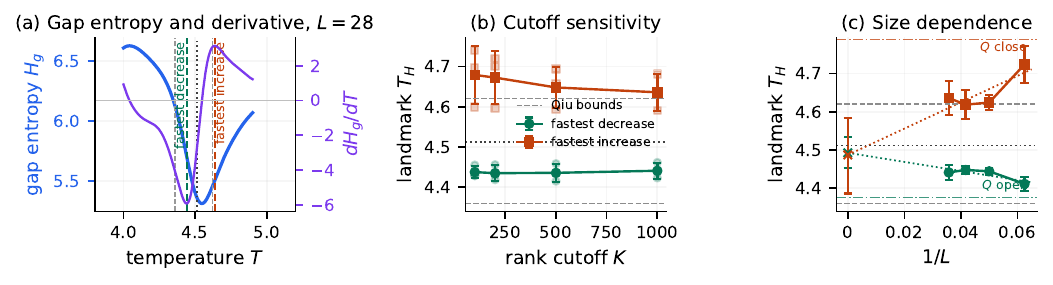}
\caption{Gap-entropy landmarks and comparison with the rigorous critical-temperature bounds for the three-dimensional Ising model. (a) Gap entropy $\Hg$ and its derivative at $L=28$, $K=1000$; dashed vertical lines mark the fastest decrease and fastest increase of $\Hg$. (b) Dependence of the two entropy landmarks on rank cutoff $K$ at $L=28$. (c) Size dependence of the entropy landmarks and comparison with the opening and closure boundaries. The shaded band denotes the rigorous critical-temperature bounds from Qiu~\cite{qiu2026bounds}.}
\label{fig:3d-entropy-qiu}
\end{figure}

We further examine the internal organization of the three-dimensional spectrum through the gap entropy. Figure~\ref{fig:3d-entropy-qiu}(a) shows the gap entropy $\Hg$ and its temperature derivative at $L=28$ for a rank cutoff $K=1000$. The fastest-decrease and fastest-increase landmarks are identified from the extrema of $d\Hg/dT$. Their dependence on the rank cutoff and system size is shown in Fig.~\ref{fig:3d-entropy-qiu}(b,c), respectively. The rigorous critical-temperature bounds established by Qiu~\cite{qiu2026bounds} are included for comparison. These entropy landmarks provide an additional diagnostic of internal spectral redistribution and are distinct from the baseline-defined opening and closure thresholds.

\begin{figure}[ht]
\centering
\includegraphics[width=\textwidth]{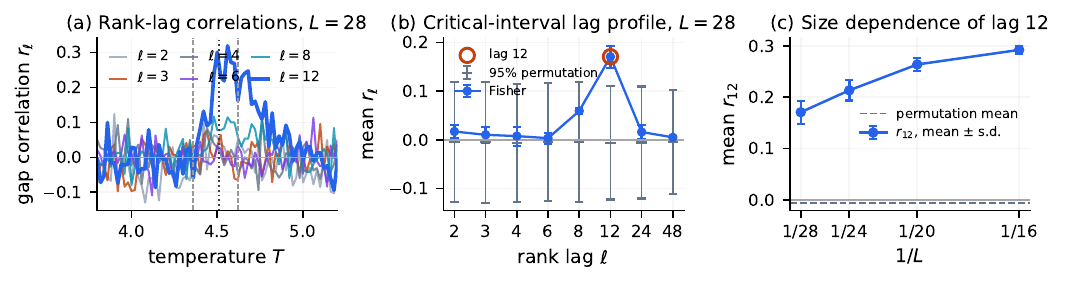}
\caption{Rank-lag correlations of logarithmic spectral gaps in the three-dimensional Ising model. (a) Detrended gap correlations as a function of temperature at $L=28$. (b) Mean rank-lag correlations over the indicated temperature interval, compared with the 95\% permutation reference. (c) System-size dependence of the lag-$12$ correlation. Error bars in (c) show the standard deviation across replicates.}
\label{fig:3d-symmetry}
\end{figure}

The rank-space organization is further examined through detrended correlations between logarithmic spectral gaps. Figure~\ref{fig:3d-symmetry}(a) displays the temperature-dependent rank-lag correlations at $L=28$. Panel (b) compares the mean correlation across the indicated temperature interval for different rank lags against the permutation reference. The lag-$12$ correlation is the most pronounced feature in this profile. Panel (c) follows the lag-$12$ correlation with system size. Its mean is positive for the displayed sizes and lies above the permutation mean, although the uncertainty is comparatively large at smaller sizes. This correlation analysis provides a diagnostic of rank-space organization; by itself, it does not establish a unique microscopic symmetry mechanism for the three-dimensional spectral groups.

Taken together, these results demonstrate that the
opening--closure reorganization of the subleading
spectrum also occurs in the three-dimensional Ising
model. The extrapolated opening boundaries fall
within the rigorous critical-temperature bounds,
whereas closure extends into the high-temperature
disordered phase. The entropy and rank-correlation
analyses further characterize the internal
organization of the spectrum. These findings provide
complementary evidence that the spectral
reorganization identified in two dimensions
extends beyond two-dimensional systems.

\bibliography{references}